\documentclass[10pt,letterpaper]{article}
\usepackage[margin=0.82in]{geometry}
\usepackage{amsmath,amssymb,xcolor}
\usepackage{iftex}
\usepackage[T1]{fontenc}
\makeatletter
\@ifundefined{KOMAClassName}{
  \IfFileExists{parskip.sty}{%
    \usepackage{parskip}
  }{
    \setlength{\parindent}{0pt}
    \setlength{\parskip}{6pt plus 2pt minus 1pt}}
}{
  \KOMAoptions{parskip=half}}
\makeatother
\usepackage{longtable,booktabs,array}
\usepackage{calc} 
\usepackage{etoolbox}
\makeatletter
\patchcmd\longtable{\par}{\if@noskipsec\mbox{}\fi\par}{}{}
\makeatother
\IfFileExists{footnotehyper.sty}{\usepackage{footnotehyper}}{\usepackage{footnote}}
\makesavenoteenv{longtable}
\usepackage{graphicx}
\makeatletter
\newsavebox\pandoc@box
\newcommand*\pandocbounded[1]{
  \sbox\pandoc@box{#1}%
  \Gscale@div\@tempa{\textheight}{\dimexpr\ht\pandoc@box+\dp\pandoc@box\relax}%
  \Gscale@div\@tempb{\linewidth}{\wd\pandoc@box}%
  \ifdim\@tempb\p@<\@tempa\p@\let\@tempa\@tempb\fi
  \ifdim\@tempa\p@<\p@\scalebox{\@tempa}{\usebox\pandoc@box}%
  \else\usebox{\pandoc@box}%
  \fi%
}
\def\fps@figure{htbp}
\makeatother
\NewDocumentCommand\citeproctext{}{}

\makeatletter
 \let\@cite@ofmt\@firstofone
 \def\@biblabel#1{}
 \def\@cite#1#2{{#1\if@tempswa , #2\fi}}
\makeatother
\newlength{\cslhangindent}
\newlength{\csllabelwidth}
\newenvironment{CSLReferences}[2] 
 {\begin{list}{}{%
  \setlength{\itemindent}{0pt}
  \setlength{\leftmargin}{0pt}
  \setlength{\parsep}{0pt}
  \ifodd #1
   \setlength{\leftmargin}{\cslhangindent}
   \setlength{\itemindent}{-1\cslhangindent}
  \fi
  \setlength{\itemsep}{#2\baselineskip}}}
 {\end{list}}
\usepackage{calc}

\newcommand{\CSLLeftMargin}[1]{\parbox[t]{\csllabelwidth}{\strut#1\strut}}
\newcommand{\CSLRightInline}[1]{\parbox[t]{\linewidth - \csllabelwidth}{\strut#1\strut}}

\ifLuaTeX
\usepackage[bidi=basic]{babel}
\else
\usepackage[bidi=default]{babel}
\fi
\babelprovide[main,import]{american}

\def\languageshorthands#1{}
\ifLuaTeX
  \usepackage[english]{selnolig} 
\fi
\providecommand{\tightlist}{%
  \setlength{\itemsep}{0pt}\setlength{\parskip}{0pt}}
\usepackage{bookmark}
\IfFileExists{xurl.sty}{\usepackage{xurl}}{} 
\hypersetup{
  pdftitle={Deploying and Optimizing SmolVLA Base on AMD XDNA 2},
  pdfauthor={Haoyue Zhang},
  pdflang={en-US},
  hidelinks,
  pdfcreator={LaTeX via pandoc}}
\graphicspath{{./}}
\usepackage{etoolbox,needspace,xurl}
\usepackage{placeins}
\AtBeginEnvironment{longtable}{\small}
\BeforeBeginEnvironment{longtable}{\FloatBarrier}
\BeforeBeginEnvironment{Shaded}{\par\noindent\begin{minipage}{\linewidth}}
\AfterEndEnvironment{Shaded}{\end{minipage}\par}
\makeatletter
\def\fps@figure{htbp}
\makeatother

\title{Deploying and Optimizing SmolVLA Base on AMD XDNA
2\\[7pt]\large Technical Report}
\author{Haoyue Zhang\\[4pt]
  \small Cornell University, Ithaca, NY, USA}
\date{\small December 5, 2026}
\begin{document}
\maketitle
\begin{abstract}
We adapted a first-generation AMD XDNA deployment to run the pretrained
SmolVLA Base 450M policy on XDNA 2. Getting the model to execute
required correcting kernel interfaces, data layouts, and memory
allocation for AIE2P. The first working versions still submitted many
small kernels and repeatedly moved intermediate results. We reorganized
Vision into persistent layer programs, completed the Connector reduction
within one device graph, and reused buffers and weights across the
Backbone and Action Expert. Tests with varying observations also exposed
errors in cache reuse, normalization precision, and nonlinear
evaluation. After these corrections, all core forward arithmetic runs on
the NPU with a representative end-to-end latency of 1.461 s, compared
with 0.516 s for PyTorch on the same host CPU. Final actions pass the
fixed PyTorch elementwise tolerance in all 25 synthetic, 100 DROID
replay, and eight additional cases. Some internal twelve-layer Vision
tensors still exceed that tolerance.
\end{abstract}
\begingroup
\small
\tableofcontents
\endgroup
\clearpage
\section{Introduction}\label{introduction}

SmolVLA predicts robot actions from camera images, a language
instruction, and robot state {[}1{]}. Its Vision encoder processes the
images, its language Backbone encodes the observation once, and its
Action Expert uses that result repeatedly during denoising. We deployed
these components on the XDNA 2 neural processing unit (NPU) and measured
their end-to-end (E2E) inference latency.

We began with the first-generation AMD XDNA deployment of Liang et al.
{[}2{]}. Its kernels and host interfaces needed adaptation to the AIE2P
compute cores in XDNA 2 before the pipeline could run. We then extended
it to the official SmolVLA Base checkpoint with three cameras and ten
denoising steps.

Once the pipeline ran, the next problem was the amount of work needed to
launch and connect its kernels. Residual addition was split into
independent blocks, each Vision layer made many matrix calls, and
Connector returned partial products for a separate reduction. We grouped
more of this work into device programs and kept weights and buffers in
the C++ runners. In development comparisons, the Vision redesign reduced
its latency from 1.566 to 0.590 s; the Connector redesign reduced its
latency from 54.472 to 3.192 ms. Section 6 reports the final
implementation under the matched CPU/NPU protocol.

Tests with different observations exposed stale key/value (K/V) data in
the persistent runner. We separated request-specific cache validity from
the lifetime of programs, weights, and buffers, resetting the former at
each new request.

Varied-input tests also exposed errors in normalization precision and
device nonlinear evaluation. Correcting these operations brought every
tested final action within the fixed PyTorch tolerance, with the
official checkpoint and model structure unchanged.

\section{Workload and Starting Point}\label{workload-and-starting-point}

\subsection{SmolVLA Base inference}\label{smolvla-base-inference}

The workload uses the official
\allowbreak{\urlstyle{tt}\def\UrlBreaks{\do\/\do\_\do\.\do\-}\def\UrlBigBreaks{\do\/}\nolinkurl{lerobot/smolvla_base}}\allowbreak{}
checkpoint and pinned LeRobot code {[}3{]}. Each request contains three
camera observations, an instruction, robot state, and initial action
noise. The timing benchmark uses deterministic synthetic 256-by-256
camera patterns. Model-internal preparation produces 512-by-512 images;
a stride-16 patch projection creates 1,024 tokens of width 768 per
camera, followed by twelve SigLIP layers.

The Connector groups each 4-by-4 spatial token neighborhood into a
width-12,288 vector and projects it to width 960. Its 64 tokens per
camera give 192 image positions. Adding 48 language positions and one
projected state token forms a prefix of 241 positions. The sixteen-layer
SmolLM2 Backbone runs once and produces a K/V pair per layer, each K or
V with shape \texttt{{[}1,\ 5,\ 241,\ 64{]}}.

The sixteen-layer Action Expert processes 50 action tokens of width 720
for ten denoising steps. It reuses the observation's prefix K/V while
updating the action suffix, the tokens representing the current action
estimate. Alternating self- and cross-attention follow the official
cache semantics. Each step predicts an update to the noisy action
sequence; the policy applies the prescribed Euler update and repeats.
The internal action width is 32; the output interface selects the
configured six dimensions to produce \texttt{{[}1,\ 50,\ 6{]}}: one
request, fifty predicted action positions, and six coordinates per
position. The fifty action positions are distinct from the ten denoising
iterations.

\begin{figure}
\centering
\includegraphics[width=6.4in,height=\textheight,keepaspectratio]{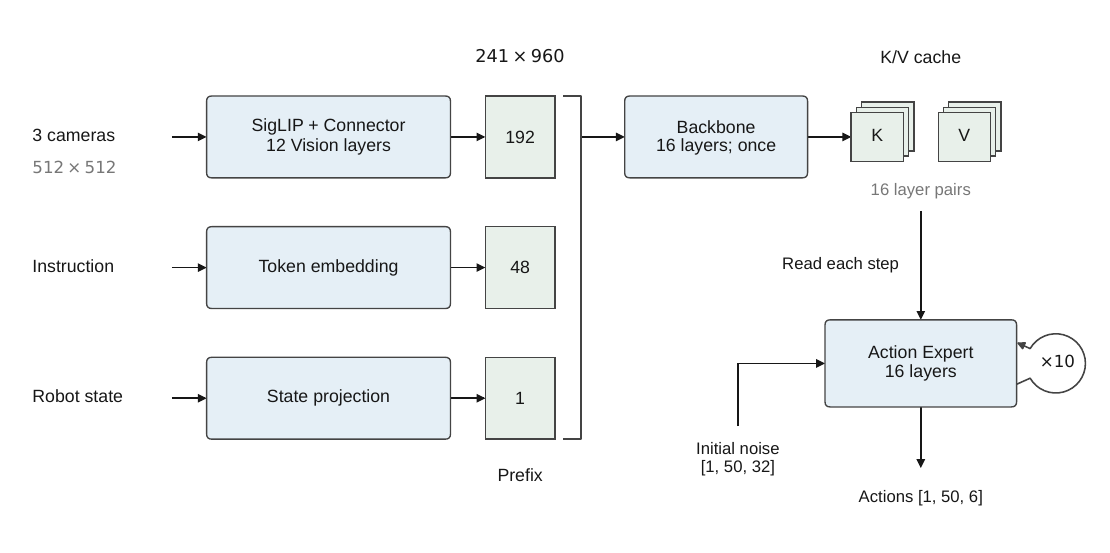}
\caption{One inference request. Image dimensions are shown after
model-internal preparation. The numbers 192, 48, and 1 count image,
language, and state token positions; concatenation forms the
241-position prefix. The Backbone generates a request-specific K/V
cache, which the Action Expert reuses across all ten denoising steps.
The loop includes the action head and Euler updates; the output
interface selects six action coordinates.}
\end{figure}

\subsection{What we inherited and what we
changed}\label{what-we-inherited-and-what-we-changed}

AMD XDNA is a spatial-dataflow NPU architecture; its second generation
is named AMD XDNA 2 {[}4{]}. Liang et al.'s first-generation
implementation combines Allo graphs, custom C++ kernels, C++ component
runners, and a CPU flow-matching action head {[}2{]}. Their paper
reports approximately 5 s after unifying execution and includes a PushT
functional experiment.

We retained the component-level organization, adapted its device
implementation to AIE2P, and placed the complete Base policy's core
action-generation arithmetic on XDNA 2. Evaluation uses the official
PyTorch policy as the numerical reference and compares CPU and NPU
inference on the same machine and software environment.

We retained Allo dataflow graphs for selected operations {[}5{]} and
used MLIR-AIR graphs for substantial parts of Vision, Connector, and
Backbone {[}6{]}. Other operations use custom AIE2P kernels integrated
through MLIR-AIE {[}7{]}, including selected projections and fused
Expert computation. We adapted upstream fused-attention graphs {[}8{]}
to keep attention intermediates close to computation {[}9{]}. Connecting
these implementations required matching their tensor layouts and
managing the buffers and caches passed between them.

\section{Making the Pipeline Run}\label{making-the-pipeline-run}

\subsection{Finding the mismatched
interfaces}\label{finding-the-mismatched-interfaces}

Python connects the model components, while C++ host runners use the
Xilinx Runtime (XRT) to load device programs, allocate buffer objects
(BOs), and submit work. Device graphs specify which compute tiles
execute the kernels and how data moves between them. For a call to work,
the graph, kernel, and runner must agree on buffer sizes, layouts, and
argument positions.

Two failures came from disagreements at these interfaces. A GELU kernel
processed eight rows although its per-core buffer contained four. A
LayerNorm runner used argument positions that no longer matched the
generated kernel. We corrected the loop bounds and argument bindings,
checked the saved operator outputs, and then reran the connected layers.

\subsection{Matching layout and memory to
AIE2P}\label{matching-layout-and-memory-to-aie2p}

AIE2P matrix-multiplication (GEMM) instructions consume operands in
fixed block layouts. The Backbone kernel, for example, reads 8-by-8
operand blocks and writes 64-element output blocks. Packing preserves
the tensor values while arranging them in this order. We changed the
packing, kernel indexing, and direct memory access (DMA) offsets
together so that each transferred block matched the kernel's operand
layout.

Physical dimensions also had to fit the tiles. Some width-720 operations
use width-768 buffers; the extra columns are zero padding and are
excluded from reductions. The 241-row prefix uses 256-row storage, with
fifteen padding rows.

DMA transfers had to respect the producer's layout and the consumer's
access width. For the Expert, this required packing two adjacent
bfloat16 (BF16) values into each 32-bit word. First-in, first-out (FIFO)
channels also had to exchange complete communication blocks, called FIFO
tokens. Transferring only part of a block could leave a kernel waiting
indefinitely.

FIFO storage and temporary values had to fit alongside each matrix tile.
We reduced tile sizes and FIFO depth where double buffering exceeded
tile memory. A parallel Backbone activation mapping stalled with a 1 KiB
core stack and ran with 4 KiB.

\subsection{Connecting the complete Base
policy}\label{connecting-the-complete-base-policy}

Too many simultaneous contexts exhausted device resources during
pipeline integration. We first staged component initialization and
released completed components' resources before starting the next. This
configuration completed inference and passed its fixed-input
final-action comparison. Later optimizations retained the resources that
could coexist across calls.

Python still follows the official component and denoising control flow.
Each fixed shape selects its device program, instructions, packing, and
output layout. The Backbone computes the prefix once; Expert
self-attention temporarily extends its cache with the current suffix,
and official logic crops that suffix after each denoising step. Table 1
gives the final division of work.

\Needspace{19\baselineskip}

\begin{longtable}[]{@{}
  >{\raggedright\arraybackslash}p{(\linewidth - 4\tabcolsep) * \real{0.3333}}
  >{\raggedright\arraybackslash}p{(\linewidth - 4\tabcolsep) * \real{0.3333}}
  >{\raggedright\arraybackslash}p{(\linewidth - 4\tabcolsep) * \real{0.3333}}@{}}
\caption{Execution placement in the evaluated deployment, including host
setup and interface work.}\tabularnewline
\toprule\noalign{}
\begin{minipage}[b]{\linewidth}\raggedright
\textbf{Component}
\end{minipage} & \begin{minipage}[b]{\linewidth}\raggedright
\textbf{XDNA 2 forward computation}
\end{minipage} & \begin{minipage}[b]{\linewidth}\raggedright
\textbf{Host responsibility}
\end{minipage} \\
\midrule\noalign{}
\endfirsthead
\toprule\noalign{}
\begin{minipage}[b]{\linewidth}\raggedright
\textbf{Component}
\end{minipage} & \begin{minipage}[b]{\linewidth}\raggedright
\textbf{XDNA 2 forward computation}
\end{minipage} & \begin{minipage}[b]{\linewidth}\raggedright
\textbf{Host responsibility}
\end{minipage} \\
\midrule\noalign{}
\endhead
\bottomrule\noalign{}
\endlastfoot
Image path & Model-internal resize/normalization, patch projection, bias
and position addition & External LeRobot input processing and buffer
layout \\
Vision & Twelve layers of linear, normalization, attention, GELU, and
residual operations & Layer control, weights, launches,
synchronization \\
Connector & Full-K projection, accumulation, BF16 boundary,
image-embedding scale & Spatial rearrangement and buffer handoff \\
Prefix and Backbone & Embedding lookup/scale, state projection, sixteen
transformer layers, K/V projections & Tokenization, masks, positions,
cache ownership \\
Action Expert & Ten sixteen-layer passes: linear, attention, norm,
activation, residual, projections, and Euler updates & Denoising
control, cache lifetime, buffer layout \\
Output & Normalized action prediction & Official slicing/interface
handling and external postprocessor \\
\end{longtable}

The host also converts static weight formats, prepares lookup tables,
and generates initial noise. XDNA 2 executes the core forward
arithmetic, while the host manages buffer layouts, transfers, and
execution control.

\section{Preserving Numerical
Behavior}\label{preserving-numerical-behavior}

\subsection{Precision and nonlinear
evaluation}\label{precision-and-nonlinear-evaluation}

BF16 stores each value in sixteen bits, whereas float32 retains more
significant bits. Early split-K paths divided a dot product along its
summation dimension K and converted each partial result to BF16 before
the full sum was available. This introduced extra rounding. We retained
wider partials or accumulators, combined them in a fixed device-side
order, and applied round-to-nearest-even (RNE) at the operator's BF16
output. RNE selects the nearest representable value; an exact midpoint
selects the value whose retained least-significant bit is even.

In the Connector, projection is rounded before embedding scale. If \(R\)
denotes BF16 RNE conversion, the sequence is \(R(sR(z))\), with
\(s=31\), the BF16 representation of \(\sqrt{960}\). The final device
epilogue implements both conversions in that order.

Patch projection has a similar requirement. Its K768 kernel forms two
float32 K384 sums, combines them, adds bias, and rounds to BF16.
Position addition then rounds again: \(R(R(p_0+p_1+b)+e)\), where
\(p_0\) and \(p_1\) are partial products, \(b\) is bias, and \(e\) is
position embedding. Keeping the partial sums inside a kernel removes an
intermediate buffer and preserves both conversions. The Vision
feed-forward network (FFN) likewise completes its up-projection and bias
before tanh-GELU; FFN-down combines its partials before the residual
boundary.

The Backbone prefix and first Expert normalization input are float32. We
preserve these inputs and their residuals; early BF16 conversion had
discarded precision before the reference did. First-layer Backbone
RMSNorm multiplies the normalized float32 value by its weight before
BF16 conversion. Later BF16-input RMSNorm rounds both before and after
that multiplication. Reductions use float32. Float32-input kernels
refine a square-root estimate three times and take its reciprocal; the
vectorized Vision and Backbone BF16-input paths refine the inverse root
directly, also three times. For RMSNorm, this scale is the reciprocal
square root of the row's mean squared value plus epsilon.

BF16's finite input domain makes device lookup practical for nonlinear
operators. Vision tanh-GELU stores outputs only for
\(2^{-10}\leq |x|<8\). Smaller inputs use correctly rounded \(x/2\);
larger finite inputs return \(x\) for positive values and signed zero
for negative values. The generator verifies these BF16 results against
PyTorch for all 65,280 finite encodings. Expert SiLU also uses a device
table. Generated once, the tables map current activations to scalar
function values during NPU inference. Vision attention evaluates
exponentials using range reduction, a 32-entry midpoint table, and a
quadratic correction before BF16 conversion.

Expert attention uses native BF16 score and value products, with float32
scores, running maxima, normalization sums, and output accumulators. Its
range-reduced cubic exponential produces unnormalized weights, converted
to BF16 for the value product; the accumulated output is divided by the
normalization sum. Connector projection, Backbone linears, and shared
policy projections also use native BF16 products. Vision linears and
selected Expert linear and gate/up kernels retain BFP16 operands and
wider \texttt{accfloat} accumulation {[}10{]}. BFP16 shares exponents
within blocks, unlike BF16. Static Expert weights are packed with RNE
before inference. We validated these changes through all ten denoising
steps; Section 6.4 reports final-action coverage.

\subsection{Reference and comparison
procedure}\label{reference-and-comparison-procedure}

The fixed-input reference uses official snapshot \texttt{c83c316}, seed
\texttt{20260806}, and pinned PyTorch/LeRobot code. The CPU environment
uses Python 3.12.13 and PyTorch 2.11.0+cpu. For final-action evaluation,
we load saved tensors as float32, apply the primary comparison to those
values, and accumulate error and cosine metrics in float64. For
prediction \(x\) and reference \(r\), the primary elementwise condition
is

\[|x_i-r_i| \leq 0.1 + 0.1|r_i|.\]

A final-action case is one complete inference from a specified
three-camera observation, instruction, state, and noise seed. Its output
has 300 values: fifty action positions times six coordinates. It passes
only when all 300 values meet this condition and both prediction and
reference contain no NaN or Inf. The tolerance adds an absolute
allowance of 0.1 to a relative allowance of 10\% of each reference
value. It comes from the inherited first-generation XDNA repository's
Vision, text, Expert, and E2E regression tests and is held fixed during
optimization.

We also report maximum and mean absolute error, maximum relative error
with a \(10^{-12}\) denominator floor, global cosine after flattening
the tensor, and

\[\mathrm{NRMSE}=\sqrt{\frac{\operatorname{mean}((x-r)^2)}{\max(\operatorname{mean}(r^2),10^{-12})}}.\]

The secondary MLIR-AIR SmolVLA criterion {[}11{]} uses the median of
fifty per-action-row cosines, each over six coordinates, with zero-norm
rows contributing zero. It requires that median to be at least 0.99 and
nMSE to be at most 0.04, where

\[\mathrm{nMSE}=\frac{\operatorname{mean}((x-r)^2)}{\max(\operatorname{mean}(r^2),10^{-12})}.\]

Table 5 uses global cosine; Table 6 uses the upstream row-median
definition recomputed from saved outputs. Mismatch rate is the fraction
failing the primary elementwise condition. NRMSE measures overall error
relative to reference magnitude, while cosine measures directional
agreement. Primary and secondary pass counts are reported separately. A
large maximum relative error near a zero reference value can coexist
with a primary pass because the primary condition includes an absolute
allowance.

To locate an error, we feed the same saved input to an operator and its
reference. We then run the two pipelines independently to test
accumulated differences across layers. One-layer checks precede
twelve-layer and E2E checks. Candidate/control byte comparisons identify
changes introduced by an optimization; PyTorch comparisons quantify
reference error.

\section{Reducing Latency}\label{reducing-latency}

An early complete Base configuration took 29.078 s, including 26.461 s
in Vision. It was designed to follow reference arithmetic closely, using
96-term K partitions, compensated accumulation, and CPU-style attention
arithmetic executed on XDNA 2. Final actions passed the fixed
comparison, although the propagated twelve-layer Vision test retained
seven mismatches.

The faster route used fused two-head attention and single K768
accumulation. A complete checkpoint took 5.342 s after integration
fixes. The two routes differ in arithmetic and graph structure; the
optimizations below continue from the faster route. Figure 4 separates
this route choice from later development.

\subsection{Giving Vision more work per
submission}\label{giving-vision-more-work-per-submission}

Residual addition was initially submitted in independent 64-by-64
blocks. We enlarged them to 256-by-256, retaining float32 addition and
BF16 RNE output. The three-process E2E median fell from 5.342 to 4.716
s, with byte-identical twelve-layer outputs.

The larger change was to stop expressing each Vision layer as many
separate matrix and reduction calls. We reorganized it into three
persistent MLIR-AIR programs: normalization with Q/K/V projection; fused
attention; and output projection with residual, normalization, and FFN.
A fourth program handles the final LayerNorm. The C++ runner loads all
twelve layers' weights once and keeps the programs and BOs alive. Two
device buffers alternate between layers instead of returning each
intermediate to the host.

Three cameras share the same weights, so the final runner batches their
row-wise operations as 3,072 tokens. Attention uses three separate
camera ranges. Its fused graph computes query-key scores, applies
softmax, and multiplies by values without returning the score and
probability intermediates to the host. Vision schedules its twelve heads
in groups of two. The Backbone uses a four-head graph. Expert attention
runs inside its unified program, which schedules all fifteen heads in
one runner request.

With these changes, the Vision median fell from 1.566 to 0.590 s, a
2.65-fold speedup. At the corresponding checkpoints, E2E fell from 4.250
to 3.309 s. Repeated runs of the redesigned path produced identical
outputs and passed the fixed final-action test.

We also removed redundant layout work before Vision. Non-overlapping
patch extraction only rearranges existing BF16 values, so a C++ pack
writes the projection's input layout directly, replacing 384 im2col
dispatches across three cameras. Projection, bias, and position addition
remain on XDNA 2.

\subsection{Completing the Connector reduction on
device}\label{completing-the-connector-reduction-on-device}

The Connector's logical projection is \(M=192\), \(K=12288\), \(N=960\):
192 token rows, 12,288 input features to sum over, and 960 output
features. The long K dimension originally became many small matrix
products. Early versions returned sixteen float32 partial matrices to
the host; a device reducer removed that host arithmetic, but the later
split-K schedule still required separate projection and accumulation
tasks.

We replaced that schedule with one upstream-derived MLIR-AIR graph for
the full projection. It stacks the three cameras' 64-row matrices along
M and schedules the complete K reduction across its compute tiles. The
host supplies the spatially rearranged input and launches the program.
The device epilogue, the final operations before output, preserves the
BF16 conversion before embedding scale.

In the component A-B-B-A comparison, A denotes the control and B the
candidate; reversing their order limits systematic run-order effects.
Pooled median latency fell from 54.472 to 3.192 ms, a 17.06-fold
speedup. Outputs were repeatable and passed the fixed component
reference criterion.

\subsection{Reusing work in the Backbone and
Expert}\label{reusing-work-in-the-backbone-and-expert}

The Backbone runs sixteen layers once. Its runner retains pre- and
post-attention programs, weights, and layer storage, with a separate NPU
attention service between them. Fixed memory-mapped (mmap) file slots
carry input, Q/K/V, attention output, and layer output; each layer
overwrites the same slots. Python and C++ access these shared host-side
exchange buffers without creating a new set of files for every layer.
The observation's sixteen-layer K/V cache is stored separately. With the
Expert unchanged, this change reduced E2E from 3.309 to 3.074 s.

The Expert repeats its sixteen layers ten times, so setup and transfers
recur much more often than in the Backbone. We kept weights,
instructions, contexts, and scratch buffers in its runner throughout
denoising. Cross-attention K/V projections are computed once per
observation on XDNA 2 and reused; later steps send the changing query.
Self-attention also refreshes the current suffix. Keeping these contexts
alive required enough device capacity, so we reduced the embedding graph
from 32 to sixteen compute tiles.

The persistent Expert runner initially returned gate/up output to the
host for repacking before FFN-down. We changed the producer to write
adjacent BF16 values as packed 32-bit words and changed the consumer's
DMA stride to read that same BO directly. This removed the download,
host repack, and upload. E2E fell from 2.808 to 2.737 s in the A-B-B-A
comparison, with unchanged actions.

\begin{figure}
\centering
\includegraphics[width=6.4in,height=\textheight,keepaspectratio]{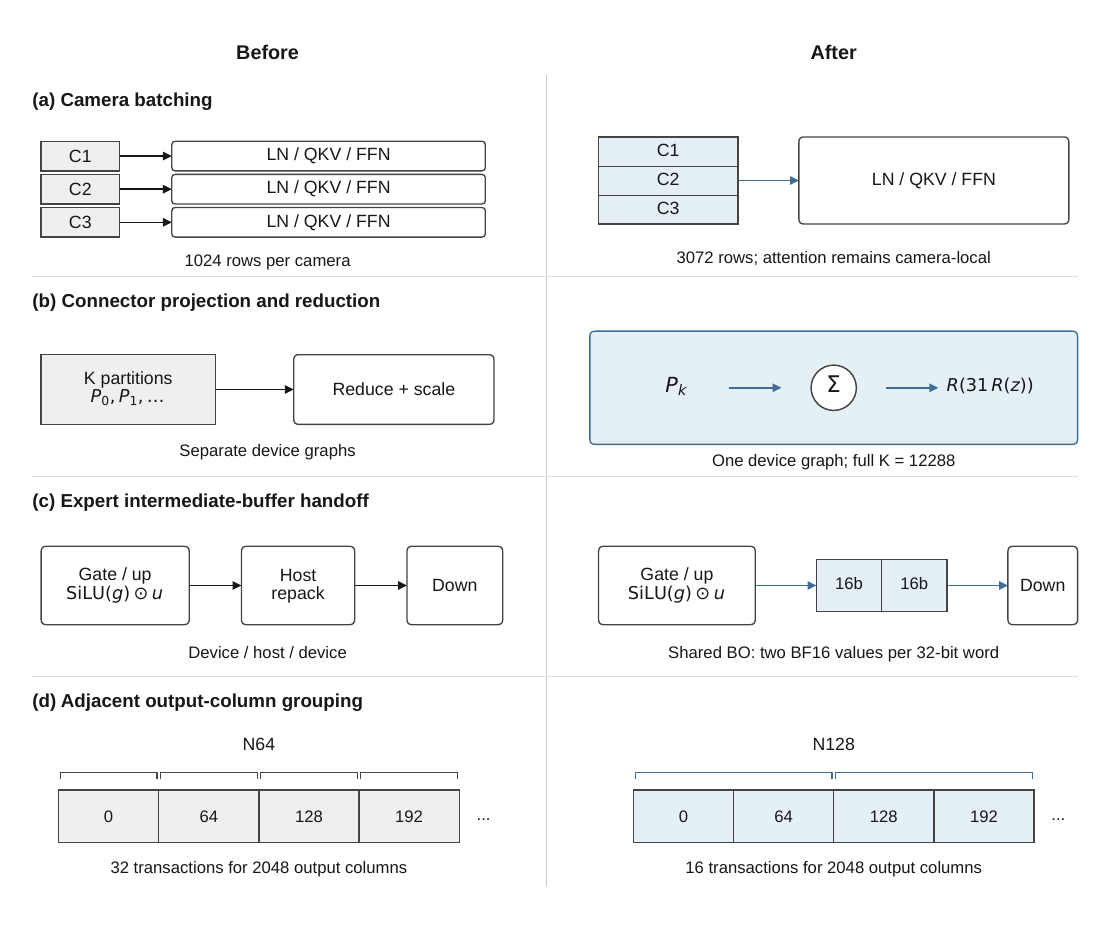}
\caption{Data layout and submission changes, before (left) and after
(right). Blue highlights changed batching, grouping, and buffer
handoffs; unchanged operators are unfilled. (a) Three 1024-row camera
tensors share row-wise operators and weights; attention remains
camera-local. (b) Connector combines projection and reduction into one
device graph. \(P_k\) denotes a K-partition product, \(z\) their sum,
and R BF16 round-to-nearest-even conversion. (c) The gate and up
projections produce \(g\) and \(u\). The producer packs the gated result
into two BF16 values per 32-bit word; FFN-down reads the same buffer
object (BO), eliminating host repacking. (d) Each cell is a 64-column
block labeled by its first column; brackets group blocks into
transactions. Pairing adjacent blocks halves the submission count
without changing the 2048-column output of either projection.}
\end{figure}

We also folded policy bias and activation, selected rotary positional
embedding (RoPE) rotations, and residual-plus-next-normalization into
existing programs. The last combines a layer's skip-input addition with
the normalization that follows it. Action projections and Euler updates,
which apply the predicted changes to the noisy actions, use the Expert
context. This reduces separate calls inside the ten-step loop.

Pairing adjacent Expert output-column blocks reduced thirty-two N64
transactions to sixteen N128 transactions for the 2,048-column gate/up
computation. Here a transaction is a submitted device work unit. Each
now covers 128 consecutive output columns of each projection instead of
64. The full output width is unchanged, with fewer submissions and
repeated transfers. ABBA/BAAB tests with twenty warmups and 320 requests
per route and order reduced complete-MLP latency from 1.876 to 1.238 ms
(34.0\%), with unchanged bytes. Associated three-process E2E medians
fell from 1,353.817 to 1,264.194 ms (6.62\%).

\subsection{Request-scoped cache
validity}\label{request-scoped-cache-validity}

Changing-observation tests exposed a cache-lifetime error in the
persistent runner. Python reused Expert Flash slot names, while the C++
runner still marked the previous prefix K/V contents as valid. A new
request could therefore read the previous observation's cache.

We added a reset at the start of each request to invalidate those flags.
Contexts, immutable weights, and allocated storage stay in place; the
device writes the current observation's K/V before use. Within a
request, the cache retains this prefix while temporary suffix entries
are cropped between denoising steps. Figure 3 shows the retained Vision
resources and distinguishes these three lifetimes.

\begin{figure}
\centering
\includegraphics[width=6.4in,height=\textheight,keepaspectratio]{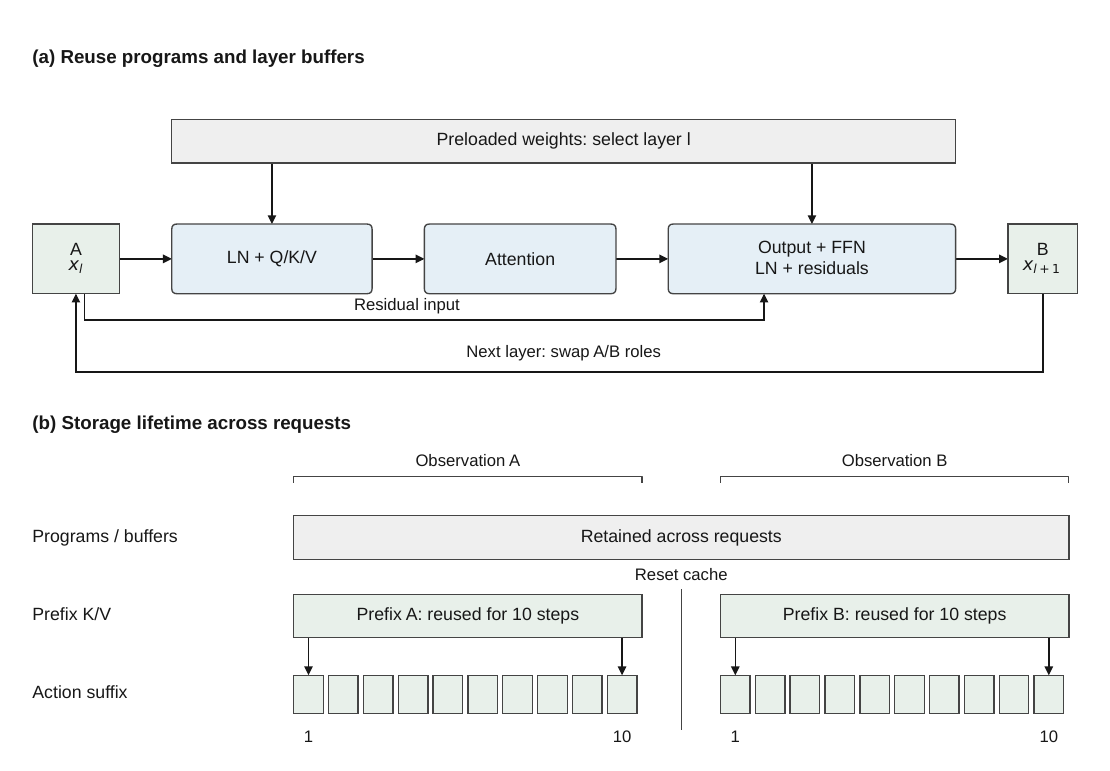}
\caption{Reusing programs and storage. (a) Three persistent Vision
programs select preloaded layer weights and exchange intermediate
tensors on device. Layer buffers A and B swap roles after each layer;
the return arrow denotes this role swap, not a tensor copy. LN denotes
LayerNorm; the final post-encoder normalization is not shown in the
diagram. (b) Programs, contexts, weights, and allocated buffers survive
request boundaries. Prefix K/V is built once per observation and reused
across ten denoising steps. Self-attention refreshes the action suffix
each step and crops the cache back to the 241-token prefix afterward.
Bar widths indicate logical lifetime, not measured time.}
\end{figure}

Forward and reverse replay of all 133 cases produce identical actions
for each observation, even when the preceding observation changes. This
tests cache lifetime separately from the reference comparisons in
Section 4.

\begin{figure}
\centering
\includegraphics[width=6.4in,height=\textheight,keepaspectratio]{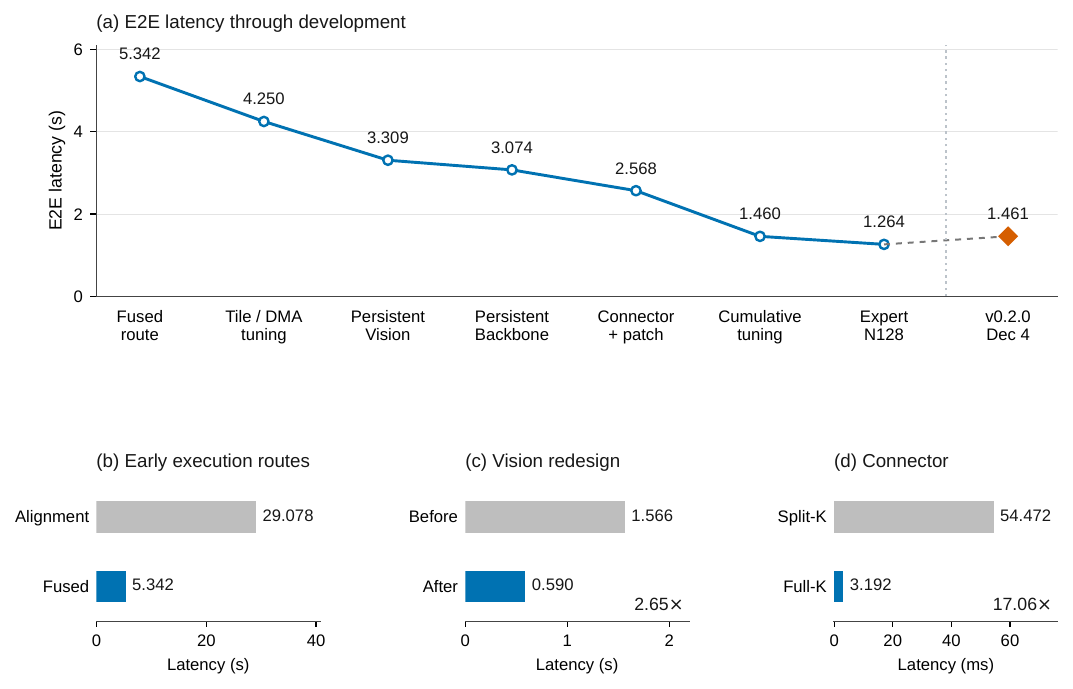}
\caption{Deployment progress and major component improvements. Panel (a)
plots E2E latency at successive development checkpoints; horizontal
positions indicate their order. The final diamond is the December 4
measurement of v0.2.0, including the numerical refinements in Section 4.
Historical checkpoints use three-process medians, except
Connector-plus-patch with six. Panel (b) compares one completed
alignment run with the fused-route checkpoint. Panels (c) and (d) show
the local Vision and Connector comparisons. Arithmetic, scheduling, and
software environments evolved across these development checkpoints.}
\end{figure}

\section{Experimental Evaluation}\label{experimental-evaluation}

\subsection{Platform and timing
protocol}\label{platform-and-timing-protocol}

The matched measurements were collected on December 4, 2026, using
release v0.2.0 on an AMD Ryzen AI Max+ 395 host with an XDNA 2 NPU,
AIE2P compute cores, and approximately 31.0 GiB of system memory. Both
backends use Linux 7.0.0-43-generic, system XRT 2.25.00, and NPU
firmware 1.1.2.65. The CPU governor is powersave, with
balance\_performance energy preference; the NPU uses its default power
mode. These settings were left unchanged. Package power limits and
memory speed/channel configuration were not measured.

CPU inference uses sixteen intra-op threads, selected by the earlier
thread sweep, and one inter-op thread. NPU orchestration uses six
intra-op threads and one inter-op thread. Both use active OpenMP
waiting, core places, and close binding; effective thread counts and
affinities are saved per process. Both load the same official
checkpoint, retain its mixed BF16/float32 parameter types, and run in
evaluation/inference mode. The three-camera observation, instruction,
state, and seed-20260806 initial noise are identical across backends.

E2E latency is measured from a preprocessed observation to the
normalized \texttt{{[}1,\ 50,\ 6{]}} action chunk. The timer includes
model-internal image processing, state padding, action unpadding,
dispatch, synchronization, request-cache invalidation, and in-call data
handling. Checkpoint loading, compilation, preloading, external
pre/postprocessing, reference comparison, reporting, and final context
teardown are outside this interval. Initial noise is generated before
timing.

For each backend, we measure both E2E without added stage timers and E2E
with stage profiling. Each mode uses three independent processes, each
with five warmups and thirty timed requests. Processes run sequentially,
reversing backend order between paired blocks; no build runs
concurrently. All requests are retained. Existing runner timers and
architecture shape/count hooks remain enabled in both modes, with
numerical comparisons outside timing. The middle of the three process
medians gives representative unprofiled latencies of 0.516 s for CPU and
1.461 s for NPU. Table 2 reports all six unprofiled processes.

\begin{longtable}[]{@{}lrrrr@{}}
\caption{Matched December 4 inference latency without added stage
timers, in milliseconds. Each process uses five warmups. CPU has sixteen
intra-op threads; NPU orchestration has six. All timed outputs pass the
fixed final-action criterion.}\tabularnewline
\toprule\noalign{}
\textbf{Route and process} & \textbf{Requests} & \textbf{Median} &
\textbf{Mean} & \textbf{P95} \\
\midrule\noalign{}
\endfirsthead
\toprule\noalign{}
\textbf{Route and process} & \textbf{Requests} & \textbf{Median} &
\textbf{Mean} & \textbf{P95} \\
\midrule\noalign{}
\endhead
\bottomrule\noalign{}
\endlastfoot
CPU, process 1 & 30 & 519.878 & 515.179 & 522.189 \\
CPU, process 2 & 30 & 516.374 & 511.538 & 519.149 \\
CPU, process 3 & 30 & 509.070 & 504.831 & 512.785 \\
XDNA 2, process 1 & 30 & 1458.823 & 1459.221 & 1465.669 \\
XDNA 2, process 2 & 30 & 1461.202 & 1460.652 & 1467.767 \\
XDNA 2, process 3 & 30 & 1463.188 & 1462.166 & 1467.715 \\
\end{longtable}

All ninety unprofiled NPU requests finish below 1.5 s. The profiled E2E
representative medians are 511.773 ms for CPU and 1461.246 ms for NPU.
Relative to the unprofiled representatives, the differences are -4.602
ms and +0.043 ms, respectively. These separate-process differences
include run-to-run variation as well as instrumentation. The raw archive
retains every warmup, timed request, process statistic, input hash, and
environment record.

\subsection{Stage attribution and
placement}\label{stage-attribution-and-placement}

Table 3 compares four functional regions in the profiled runs. Vision
includes all three cameras' internal preparation, patch embedding,
twelve layers, and final LayerNorm. Connector includes spatial grouping,
projection, scaling, and output handoff. Prefix/Backbone includes
language/state embedding, prefix assembly, and K/V construction. Action
denoising includes all ten Expert passes, action/time projections, Euler
updates, cache cropping, and output assembly. Nested timers assign
exclusive time to each region; each request's residual is its E2E minus
those four regions and covers outer policy control, cache invalidation,
and unassigned timer overhead.

\begin{longtable}[]{@{}lrr@{}}
\caption{Matched functional-region medians in milliseconds. For each
backend, the profile process with the middle E2E median supplies all
rows: CPU process 3 and NPU process 2. These are separate profiled
processes from Table 2.}\tabularnewline
\toprule\noalign{}
\textbf{Region} & \textbf{CPU} & \textbf{XDNA 2} \\
\midrule\noalign{}
\endfirsthead
\toprule\noalign{}
\textbf{Region} & \textbf{CPU} & \textbf{XDNA 2} \\
\midrule\noalign{}
\endhead
\bottomrule\noalign{}
\endlastfoot
Vision path & 252.481 & 372.798 \\
Connector & 3.598 & 7.426 \\
Prefix / Backbone & 52.381 & 242.618 \\
Action denoising and flow/assembly & 201.057 & 836.789 \\
Per-request residual & 1.506 & 1.522 \\
\end{longtable}

\begin{figure}
\centering
\includegraphics[width=6.4in,height=\textheight,keepaspectratio]{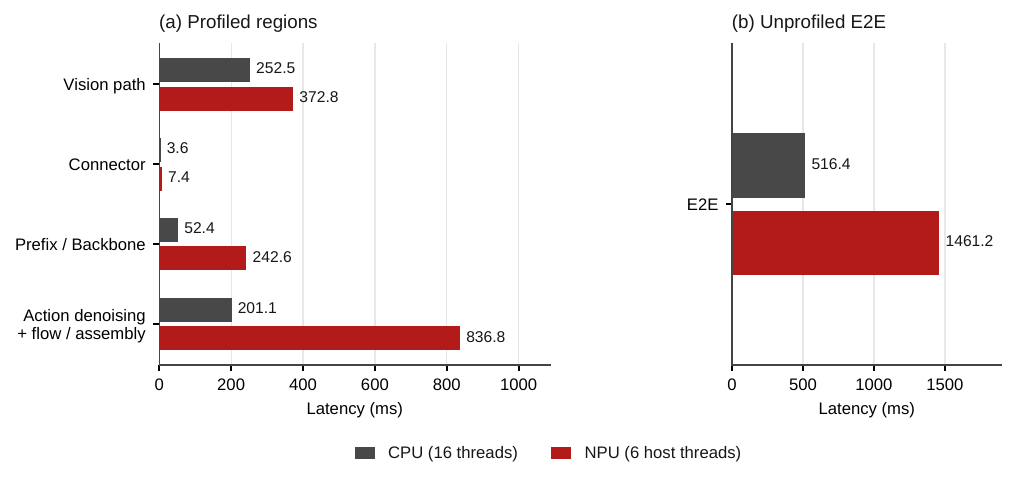}
\caption{Matched CPU/NPU timing on December 4. Panel (a) shows the four
exclusive functional regions from the representative profiled processes
in Table 3. Panel (b) shows the representative E2E medians without added
stage timers from Table 2. Bars show API wall time, including required
data handling and synchronization. Action denoising includes policy
projections, Euler updates, and output assembly.}
\end{figure}

CPU is faster in all four regions; NPU E2E is 2.83 times the CPU
latency. Within the representative NPU Vision region, image preparation
takes 10.807 ms, patch embedding 26.992 ms, and the twelve layers plus
final LayerNorm 334.453 ms. The ten Expert transformer calls take
786.366 ms within the 836.789 ms action region. These are API wall
intervals; kernel execution, dispatch, and transfer costs were not timed
separately.

\subsection{Deployment progress and major optimization
results}\label{deployment-progress-and-major-optimization-results}

The historical fast route progressed from 5.342 through 4.250 to the
1.264 s checkpoint in Figure 4. A separate thirty-request measurement of
the earlier implementation gave 1.248 s, with 19/25 synthetic and 41/100
DROID cases passing. The final version takes 1.461 s and passes 25/25,
100/100, and all eight additional cases. It retains persistent graphs,
direct buffer handoffs, and matrix grouping. Section 4 describes the
added precision: float32 inputs before the first norms, refined
normalization and nonlinear evaluation, and native BF16 products in
selected paths. The model structure and timed boundary are unchanged.
The earlier benchmark used Linux 6.17.0-35 and XRT 2.21.75; the final
measurement uses Section 6.1's environment, so this version comparison
includes both implementation and environment changes. Table 4 gives the
original local optimization comparisons.

\Needspace{19\baselineskip}

\begin{longtable}[]{@{}
  >{\raggedright\arraybackslash}p{(\linewidth - 8\tabcolsep) * \real{0.2900}}
  >{\raggedright\arraybackslash}p{(\linewidth - 8\tabcolsep) * \real{0.2500}}
  >{\raggedleft\arraybackslash}p{(\linewidth - 8\tabcolsep) * \real{0.1600}}
  >{\raggedleft\arraybackslash}p{(\linewidth - 8\tabcolsep) * \real{0.1600}}
  >{\raggedleft\arraybackslash}p{(\linewidth - 8\tabcolsep) * \real{0.1400}}@{}}
\caption{Individual optimization measurements selected from the
development record. Latencies are medians in milliseconds; reduction is
relative to each row's control.}\tabularnewline
\toprule\noalign{}
\begin{minipage}[b]{\linewidth}\raggedright
\textbf{Change}
\end{minipage} & \begin{minipage}[b]{\linewidth}\raggedright
\textbf{Measured region}
\end{minipage} & \begin{minipage}[b]{\linewidth}\raggedleft
\textbf{Control}
\end{minipage} & \begin{minipage}[b]{\linewidth}\raggedleft
\textbf{Optimized}
\end{minipage} & \begin{minipage}[b]{\linewidth}\raggedleft
\textbf{Reduction}
\end{minipage} \\
\midrule\noalign{}
\endfirsthead
\toprule\noalign{}
\begin{minipage}[b]{\linewidth}\raggedright
\textbf{Change}
\end{minipage} & \begin{minipage}[b]{\linewidth}\raggedright
\textbf{Measured region}
\end{minipage} & \begin{minipage}[b]{\linewidth}\raggedleft
\textbf{Control}
\end{minipage} & \begin{minipage}[b]{\linewidth}\raggedleft
\textbf{Optimized}
\end{minipage} & \begin{minipage}[b]{\linewidth}\raggedleft
\textbf{Reduction}
\end{minipage} \\
\midrule\noalign{}
\endhead
\bottomrule\noalign{}
\endlastfoot
Coarser residual blocks & E2E median & 5342.000 & 4716.000 & 11.72\% \\
Persistent Vision redesign & Vision median & 1565.606 & 590.129 &
62.31\% \\
Persistent Vision redesign & E2E median & 4249.811 & 3308.525 &
22.15\% \\
Persistent Backbone & E2E median & 3308.525 & 3074.079 & 7.09\% \\
Full-K Connector & Connector median & 54.472 & 3.192 & 94.14\% \\
Direct Expert buffer handoff & E2E median & 2807.691 & 2736.566 &
2.53\% \\
Paired Expert output groups & E2E median & 1353.817 & 1264.194 &
6.62\% \\
\end{longtable}

\subsection{Numerical results and
limitations}\label{numerical-results-and-limitations}

All 180 timed fixed-input NPU requests, with and without added stage
timers, produce the same finite action tensor, byte for byte. Table 5
reports this tensor's differences from PyTorch, recomputed from the
December outputs.

\Needspace{14\baselineskip}

\begin{longtable}[]{@{}lr@{}}
\caption{Fixed-input final-action comparison for the final
version.}\tabularnewline
\toprule\noalign{}
\textbf{Metric} & \textbf{Value} \\
\midrule\noalign{}
\endfirsthead
\toprule\noalign{}
\textbf{Metric} & \textbf{Value} \\
\midrule\noalign{}
\endhead
\bottomrule\noalign{}
\endlastfoot
NaN / Inf count & 0 / 0 \\
Maximum absolute error & 0.071664 \\
Mean absolute error & 0.017557 \\
Maximum relative error & 4.195839 \\
Normalized RMSE & 0.036043 \\
Global cosine similarity & 0.999389 \\
Elementwise mismatch rate & 0 \\
\end{longtable}

Table 6 reports passed cases divided by tested cases. Each case executes
the complete twelve-layer Vision, sixteen-layer Backbone, and ten
sixteen-layer Expert passes. We use three input sets:

\begin{itemize}
\tightlist
\item
  \textbf{Synthetic, 25 cases:} five constructed observations, each
  paired with five initial-noise seeds. The observations vary camera
  patterns, state, and instruction together: base patterns,
  flips/channel permutations, inverted/shifted patterns, checkerboards,
  and deterministic random images.
\item
  \textbf{DROID, 100 cases:} one midpoint observation from each of the
  100 recorded episodes in the pinned subset {[}12{]}. The two external
  cameras and wrist camera together form one case. Each uses its
  recorded state, a fixed instruction, and a specified noise seed.
\item
  \textbf{Additional, eight cases:} four blockwise-random image sets and
  four pixelwise-random image sets, each with three cameras, a generated
  six-value state, and its own noise seed. The appendix specifies how to
  regenerate all three sets.
\end{itemize}

\Needspace{12\baselineskip}

\begin{longtable}[]{@{}
  >{\raggedright\arraybackslash}p{(\linewidth - 10\tabcolsep) * \real{0.2500}}
  >{\raggedleft\arraybackslash}p{(\linewidth - 10\tabcolsep) * \real{0.1000}}
  >{\raggedleft\arraybackslash}p{(\linewidth - 10\tabcolsep) * \real{0.1250}}
  >{\raggedleft\arraybackslash}p{(\linewidth - 10\tabcolsep) * \real{0.1250}}
  >{\raggedleft\arraybackslash}p{(\linewidth - 10\tabcolsep) * \real{0.2400}}
  >{\raggedleft\arraybackslash}p{(\linewidth - 10\tabcolsep) * \real{0.1600}}@{}}
\caption{Varied-input final-action results. Each fraction is qualifying
cases / tested cases. Finite checks NaN/Inf absence; primary passes
require all 300 action values to satisfy Section 4.2. The secondary
comparator requires row-median cosine at least 0.99 and nMSE at most
0.04. Worst cosine is the minimum case-level median; worst nMSE is the
maximum case-level value.}\tabularnewline
\toprule\noalign{}
\begin{minipage}[b]{\linewidth}\raggedright
\textbf{Set}
\end{minipage} & \begin{minipage}[b]{\linewidth}\raggedleft
\textbf{Finite}
\end{minipage} & \begin{minipage}[b]{\linewidth}\raggedleft
\textbf{Primary passes}
\end{minipage} & \begin{minipage}[b]{\linewidth}\raggedleft
\textbf{Secondary passes}
\end{minipage} & \begin{minipage}[b]{\linewidth}\raggedleft
\textbf{Worst row-median cosine}
\end{minipage} & \begin{minipage}[b]{\linewidth}\raggedleft
\textbf{Worst nMSE}
\end{minipage} \\
\midrule\noalign{}
\endfirsthead
\toprule\noalign{}
\begin{minipage}[b]{\linewidth}\raggedright
\textbf{Set}
\end{minipage} & \begin{minipage}[b]{\linewidth}\raggedleft
\textbf{Finite}
\end{minipage} & \begin{minipage}[b]{\linewidth}\raggedleft
\textbf{Primary passes}
\end{minipage} & \begin{minipage}[b]{\linewidth}\raggedleft
\textbf{Secondary passes}
\end{minipage} & \begin{minipage}[b]{\linewidth}\raggedleft
\textbf{Worst row-median cosine}
\end{minipage} & \begin{minipage}[b]{\linewidth}\raggedleft
\textbf{Worst nMSE}
\end{minipage} \\
\midrule\noalign{}
\endhead
\bottomrule\noalign{}
\endlastfoot
Synthetic 5-by-5 grid & 25/25 & 25/25 & 25/25 & 0.999035 & 0.001994 \\
DROID episode midpoints & 100/100 & 100/100 & 100/100 & 0.997087 &
0.004951 \\
Additional development cases & 8/8 & 8/8 & 8/8 & 0.999280 & 0.001806 \\
\end{longtable}

All 39,900 action elements in these 133 cases pass the primary
criterion. Maximum absolute error is 0.161017 and mean absolute error is
0.017388 in normalized output units; the tolerance includes both
absolute and relative terms. In December, all 266 NPU executions pass in
forward/unprofiled and reverse/profiled order, with per-case bytes
matching the archived release. Both CPU modes also pass all 133 cases.
All three input sets were used during development and serve as numerical
regression tests.

\begin{figure}
\centering
\includegraphics[width=6.4in,height=\textheight,keepaspectratio]{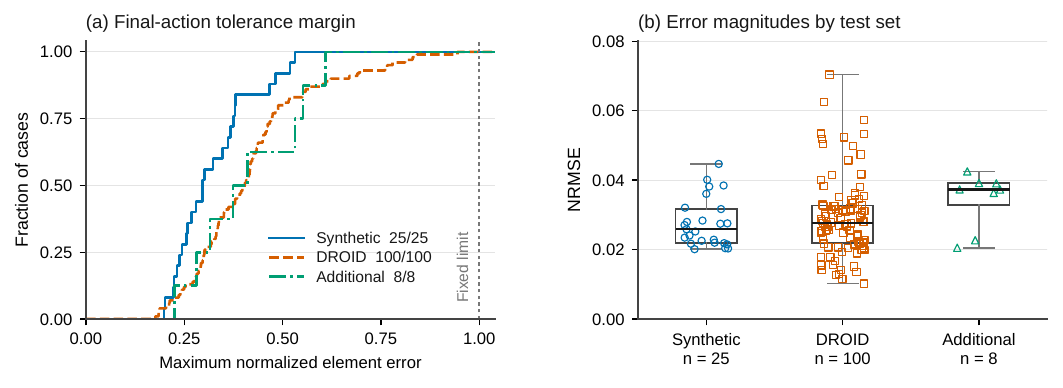}
\caption{Final-action agreement across all 133 cases. (a) Empirical
cumulative distributions of each case's largest normalized element
error, \(\max_i |x_i-r_i|/(0.1+0.1|r_i|)\). A value at most one
satisfies the primary tolerance; the vertical axis gives the fraction of
cases at or below each value. (b) Case-level NRMSE values, with boxes
spanning the interquartile range, a line at the median, and whiskers
covering the observed range. Every case is shown; horizontal offsets
separate overlapping points.}
\end{figure}

The saved isolated Vision probe for this implementation passes the
one-layer comparison. After twelve layers and final LayerNorm, mismatch
rates are 0.469\%, 0.587\%, and 2.175\% for cameras one, two, and three.
NRMSE values are 0.0513, 0.0538, and 0.0736, computed by the probe's
float32 checker. These finite, repeatable internal outputs still exceed
the elementwise tolerance. December's final-action study did not repeat
the internal probes.

\section{Discussion and
Reproducibility}\label{discussion-and-reproducibility}

\subsection{What the performance changes
show}\label{what-the-performance-changes-show}

The largest Vision and Connector improvements came from changing how
much work the device completes before returning control to the host.
Persistent layer programs and full-K reduction eliminated repeated
submissions and intermediate transfers. Matching the Expert producer and
consumer layouts removed another host round trip without changing their
arithmetic.

The cache fault shows why persistent execution needs testing across
observations as well as repeated calls. Forward and reverse replay
checked request-state reuse, while comparison with independently
computed PyTorch outputs checked numerical agreement.

The 836.789 ms action region accounts for most of the NPU latency,
followed by Vision at 372.798 ms. Repeated Expert execution is therefore
the main next optimization target. Separating its computation, dispatch,
and transfer costs would help choose the next change.

\subsection{Reproduction and artifact
availability}\label{reproduction-and-artifact-availability}

The code is archived as release \texttt{v0.2.0}, commit
\texttt{1c8ac968}, in the
\href{https://github.com/zhanghaoyue0724/smolvla-base-xdna2}{project
repository}. It includes device sources, build scripts, host runners,
and validation scripts. The repository is currently private; access can
be requested from
\href{mailto:hz783@cornell.edu}{\nolinkurl{hz783@cornell.edu}}. Official
weights and DROID data are downloaded separately. The appendix records
software versions and input definitions; the repository provides
installation and execution instructions.

The November reproduction checks used two routes: rebuilding the device
programs from source, and using a fresh clone with the matching
precompiled Release package. Both reproduced the final actions byte for
byte and passed all 133 cases under both numerical criteria in forward
and reverse order (Table 7). The December comparison reuses the clean
Release checkout at the same commit; all 217 runtime asset hashes were
verified, and its outputs still match those reproduction runs. Both
routes use the original server's pinned dependencies; compiler
installation on a new machine remains untested.

\begin{longtable}[]{@{}lrrl@{}}
\caption{Completed November reproduction checks for the unchanged v0.2.0
implementation. Counts are final-action cases passing both numerical
criteria. Per-case output bytes also match the December NPU replay.
Current timing is reported separately in Tables 2 and 3.}\tabularnewline
\toprule\noalign{}
\textbf{Runtime preparation} & \textbf{Forward} & \textbf{Reverse} &
\textbf{Per-case bytes match} \\
\midrule\noalign{}
\endfirsthead
\toprule\noalign{}
\textbf{Runtime preparation} & \textbf{Forward} & \textbf{Reverse} &
\textbf{Per-case bytes match} \\
\midrule\noalign{}
\endhead
\bottomrule\noalign{}
\endlastfoot
Local device source rebuild & 133/133 & 133/133 & Yes \\
Fresh GitHub clone and Release & 133/133 & 133/133 & Yes \\
\end{longtable}

\subsection{Limits of the evaluation}\label{limits-of-the-evaluation}

The evaluation covers fixed-shape inference on one host, using synthetic
inputs and offline DROID observations. Robot task success, energy
consumption, and held-out observations remain for future evaluation.

The cited MLIR-AIR SmolVLA revision runs Vision on the NPU and
Backbone/Expert computation on the CPU {[}11{]}. This is a different
placement from the full-NPU core path evaluated here. Our measured
baseline is the official CPU policy in Tables 2 and 3.

\section{Conclusion}\label{conclusion}

Starting from the first-generation XDNA implementation, we brought the
complete pretrained SmolVLA Base policy onto XDNA 2 and reduced the
overhead of its initial kernel-by-kernel execution. The main changes
were persistent Vision programs, device-side Connector reduction, and
reuse of Backbone and Expert resources. After correcting cache reuse and
numerical operations, the final deployment passes all 133 tested
final-action cases at the fixed PyTorch tolerance. Its representative
latency is 1.461 s; the matched CPU policy takes 0.516 s. The next
priorities are the remaining internal Vision discrepancies and the cost
of repeated Expert execution.

\Needspace{10\baselineskip}

\section*{Acknowledgments}\label{acknowledgments}
\addcontentsline{toc}{section}{Acknowledgments}

I thank Professor Zhiru Zhang for his guidance and support, Xiaoyu Liang
for sharing the first-generation AMD XDNA implementation that provided
the starting point for this work, and Jiajie Li for discussions and
suggestions on SmolVLA and NPU deployment. This work was carried out in
the Zhang Research Group within Cornell University's Computer Systems
Laboratory. I also thank the contributors to Allo, MLIR-AIR, MLIR-AIE,
and LeRobot for the tools and implementations used in this project.

\section*{References}\label{references}
\addcontentsline{toc}{section}{References}

\phantomsection\label{refs}

\Needspace{40\baselineskip}\setlength{\parskip}{0pt}

\section*{Appendix. Evaluation and Reproduction
Details}\label{appendix.-evaluation-and-reproduction-details}
\addcontentsline{toc}{section}{Appendix. Evaluation and Reproduction
Details}

\subsection*{Software versions}\label{software-versions}
\addcontentsline{toc}{subsection}{Software versions}

The evaluated implementation is release \texttt{v0.2.0}, commit
\texttt{1c8ac968}, with official policy snapshot \texttt{c83c316}.
Sections 4.2 and 6.1 specify the reference, numerical criterion,
hardware, and runtime environment.

Source dependencies are Allo \texttt{36bc03ed}, MLIR-AIR
\texttt{d0e522bb}, MLIR-AIE \texttt{07320d68}, and LeRobot
\texttt{ff7cc3de}. The
\href{https://github.com/zhanghaoyue0724/smolvla-base-xdna2/blob/06bc809d215fcbeffc5f959fce6bb9e26f5e48b8/docs/REPRODUCIBILITY.md}{reproduction
guide} gives their full identifiers, compiler package versions,
checkpoint hashes, and build commands.

\subsection*{Offline replay inputs}\label{offline-replay-inputs}
\addcontentsline{toc}{subsection}{Offline replay inputs}

The DROID subset is
\allowbreak{\urlstyle{tt}\def\UrlBreaks{\do\/\do\_\do\.\do\-}\def\UrlBigBreaks{\do\/}\nolinkurl{lerobot/droid_100}}\allowbreak{},
revision
\allowbreak{\urlstyle{tt}\def\UrlBreaks{\do\/\do\_\do\.\do\-}\def\UrlBigBreaks{\do\/}\nolinkurl{87301a2d2e99340e2010c9ef0f1d8e780b08aaf9}}\allowbreak{}.
We select the midpoint index of each episode's half-open frame interval.
The ordered source cameras
\allowbreak{\urlstyle{tt}\def\UrlBreaks{\do\/\do\_\do\.\do\-}\def\UrlBigBreaks{\do\/}\nolinkurl{exterior_image_1_left}}\allowbreak{},
\allowbreak{\urlstyle{tt}\def\UrlBreaks{\do\/\do\_\do\.\do\-}\def\UrlBigBreaks{\do\/}\nolinkurl{exterior_image_2_left}}\allowbreak{},
and
\allowbreak{\urlstyle{tt}\def\UrlBreaks{\do\/\do\_\do\.\do\-}\def\UrlBigBreaks{\do\/}\nolinkurl{wrist_image_left}}\allowbreak{}
map to policy cameras one, two, and three. Decoded 180-by-320 RGB frames
are resized with aspect-preserving zero padding to 256-by-256 before
model-internal preparation.

The state input takes entries zero through five of the seven-value
dataset state, whose metadata names are motor\_0 through motor\_6. Both
paths use these six values directly. The dataset metadata leaves
physical units and the mapping to checkpoint robot coordinates
unspecified. The checkpoint config selects mean/std normalization for
state, but its processor state file omits observation-state statistics,
so the pinned LeRobot normalizer passes the values through unchanged.

The fixed DROID instruction is ``Pick up the red block and place it in
the box''. Case indices zero through ninety-nine use seeds 20261000
through 20261099. Both backends draw float32 standard-normal noise of
shape \texttt{{[}1,\ 50,\ 32{]}} with the same seeded CPU PyTorch
generator before inference. The synthetic grid uses seeds 20260806
through 20260810 for each of its five observations. For additional case
\(j\), zero through seven, NumPy seed \(2026111100+j\) generates three
RGB images and a six-value state sampled uniformly from \([-1,1]\). Even
indices expand 16-by-16 random uint8 images by repeating each pixel into
a 16-by-16 block; odd indices use 256-by-256 random uint8 images
directly. Images are converted to float32 and divided by 255. These
cases use the same fixed instruction as DROID and action-noise seed
\(2026112100+j\). Comparisons use normalized action chunks before
external postprocessing.

\subsection*{Reproduction entry points}\label{reproduction-entry-points}
\addcontentsline{toc}{subsection}{Reproduction entry points}

The repository's
\href{https://github.com/zhanghaoyue0724/smolvla-base-xdna2/blob/06bc809d215fcbeffc5f959fce6bb9e26f5e48b8/docs/IMPLEMENTATION.md}{implementation
guide} maps components to source files. The reproduction guide provides
input generation, independent PyTorch references, replay, and NPU-only
timing. The separate
\href{https://github.com/zhanghaoyue0724/smolvla-base-xdna2/blob/06bc809d215fcbeffc5f959fce6bb9e26f5e48b8/docs/CPU_NPU_EVALUATION.md}{CPU/NPU
evaluation guide} links the December request CSVs and measurement
scripts. Its Release attachment,
\allowbreak{\urlstyle{tt}\def\UrlBreaks{\do\/\do\_\do\.\do\-}\def\UrlBigBreaks{\do\/}\nolinkurl{smolvla-v0.2.0-cpu-npu-study-20261204.zip}}\allowbreak{},
contains the executed commands, timer intervals, saved actions and
references, source/input hashes, and process settings. Source rebuilding
and the optional device package are the two runtime preparation routes
in Table 7.

\begin{CSLReferences}{0}{0}
\bibitem[\citeproctext]{ref-smolvla}
\CSLLeftMargin{{[}1{]} }%
\CSLRightInline{M. Shukor \emph{et al.}, {``{SmolVLA}: A
vision-language-action model for affordable and efficient robotics.''}
arXiv:2506.01844, 2025. doi:
\href{https://doi.org/10.48550/arXiv.2506.01844}{10.48550/arXiv.2506.01844}.}

\bibitem[\citeproctext]{ref-ryzen1}
\CSLLeftMargin{{[}2{]} }%
\CSLRightInline{X. Liang, E. Cao, C.-N. Kao, D. Lin, J. Li, and Z.
Zhang, {``Reconfigurable computing challenge: Deploying {SmolVLA} model
on an {AMD XDNA NPU},''} in \emph{IEEE 34th annual international
symposium on field-programmable custom computing machines (FCCM)}, 2026,
pp. 294--298. doi:
\href{https://doi.org/10.1109/FCCM68464.2026.00075}{10.1109/FCCM68464.2026.00075}.}

\bibitem[\citeproctext]{ref-lerobot}
\CSLLeftMargin{{[}3{]} }%
\CSLRightInline{LeRobot Contributors, {``{LeRobot}: {SmolVLA} policy
implementation.''} 2026. Accessed: Oct. 29, 2026. {[}Online{]}.
Available:
\url{https://github.com/huggingface/lerobot/tree/ff7cc3de1de830f5f3276918a013d04bdf9ea4be}}

\bibitem[\citeproctext]{ref-amdxdna}
\CSLLeftMargin{{[}4{]} }%
\CSLRightInline{AMD, {``{AMD XDNA} architecture.''} 2026. Accessed: Nov.
06, 2026. {[}Online{]}. Available:
\url{https://www.amd.com/en/technologies/xdna.html}}

\bibitem[\citeproctext]{ref-allo}
\CSLLeftMargin{{[}5{]} }%
\CSLRightInline{H. Chen, N. Zhang, S. Xiang, Z. Zeng, M. Dai, and Z.
Zhang, {``{Allo}: A programming model for composable accelerator
design,''} \emph{Proceedings of the ACM on Programming Languages}, vol.
8, no. PLDI, pp. 593--620, 2024, doi:
\href{https://doi.org/10.1145/3656401}{10.1145/3656401}.}

\bibitem[\citeproctext]{ref-air}
\CSLLeftMargin{{[}6{]} }%
\CSLRightInline{E. Wang \emph{et al.}, {``From loop nests to silicon:
Mapping {AI} workloads onto {AMD NPUs} with {MLIR-AIR}.''}
arXiv:2510.14871, 2025. doi:
\href{https://doi.org/10.48550/arXiv.2510.14871}{10.48550/arXiv.2510.14871}.}

\bibitem[\citeproctext]{ref-mliraie}
\CSLLeftMargin{{[}7{]} }%
\CSLRightInline{MLIR-AIE Contributors, {``{MLIR-AIE}: An {MLIR}-based
toolchain for {AMD AI Engine} devices.''} 2026. Accessed: Oct. 29, 2026.
{[}Online{]}. Available:
\url{https://github.com/Xilinx/mlir-aie/tree/07320d6831b17e4a4c436d48c3301a17c1e9f1cd}}

\bibitem[\citeproctext]{ref-xdnaflash}
\CSLLeftMargin{{[}8{]} }%
\CSLRightInline{E. Wang \emph{et al.}, {``Programming {AMD XDNA} {NPUs}
with open-source compiler tools: A {FlashAttention} case study.''}
arXiv:2609.21264, 2026. doi:
\href{https://doi.org/10.48550/arXiv.2609.21264}{10.48550/arXiv.2609.21264}.}

\bibitem[\citeproctext]{ref-flashattention}
\CSLLeftMargin{{[}9{]} }%
\CSLRightInline{T. Dao, D. Y. Fu, S. Ermon, A. Rudra, and C. Ré,
{``{FlashAttention}: Fast and memory-efficient exact attention with
{IO}-awareness,''} in \emph{Advances in neural information processing
systems}, 2022, pp. 16344--16359. Available:
\url{https://papers.neurips.cc/paper_files/paper/2022/hash/67d57c32e20fd0a7a302cb81d36e40d5-Abstract-Conference.html}}

\bibitem[\citeproctext]{ref-aieapi}
\CSLLeftMargin{{[}10{]} }%
\CSLRightInline{AMD, {``{AI Engine API} user guide: Matrix
multiplication.''} 2025. Accessed: Nov. 06, 2026. {[}Online{]}.
Available:
\url{https://download.amd.com/docnav/aiengine/xilinx2025_1/aiengine_api/aie_api/doc/group__group__mmul.html}}

\bibitem[\citeproctext]{ref-airsmolvla}
\CSLLeftMargin{{[}11{]} }%
\CSLRightInline{MLIR-AIR Contributors, {``{SmolVLA} on {NPU2}:
Implementation and evaluation.''} 2026. Accessed: Nov. 06, 2026.
{[}Online{]}. Available:
\url{https://github.com/Xilinx/mlir-air/tree/d0e522bbe3c9a4cf9dd3f0473f89c3159a7dba1e/programming_examples/llms/smolvla}}

\bibitem[\citeproctext]{ref-droid}
\CSLLeftMargin{{[}12{]} }%
\CSLRightInline{A. Khazatsky, K. Pertsch, S. Nair, \emph{et al.},
{``{DROID}: A large-scale in-the-wild robot manipulation dataset,''} in
\emph{Robotics: Science and systems}, 2024. doi:
\href{https://doi.org/10.15607/RSS.2024.XX.120}{10.15607/RSS.2024.XX.120}.}

\end{CSLReferences}
\end{document}